\documentclass[twocolumn]{aastex701}

\usepackage{amsmath}

\makeatletter
\def\dataset{\def\doi##1{https://doi.org/##1}%
\@ifnextchar[{\ydataset}{\xdataset}}
\makeatother

\newcommand{\Gaia}{\textit{Gaia}}
\newcommand{\lmst}{\lambda_\mathrm{MST}}
\newcommand{\lvar}{\lambda_\mathrm{var}}
\newcommand{\ltd}{\lambda_\mathrm{TD}}
\newcommand{\lint}{\lambda_\mathrm{int}}
\newcommand{\lrf}{\lambda_\mathrm{rf}^\mathrm{eff}}
\newcommand{\mwin}{m_\mathrm{win}}
\newcommand{\msvar}{m_{s,\mathrm{var}}}
\newcommand{\msmod}{m_{s,\mathrm{mod}}}
\newcommand{\etaD}{\eta_{D,0}}
\newcommand{\kext}{\kappa_\mathrm{ext}}
\newcommand{\tauE}{\tau_{84}}
\newcommand{\bprp}{G_\mathrm{BP}-G_\mathrm{RP}}
\newcommand{\lens}[2]{#1\,#2}

\shorttitle{Mass-sheet constraints with Gaia variability}
\shortauthors{Kroupa}

\begin{document}

\title{Breaking the Mass-Sheet Degeneracy with \textit{Gaia} Quasar Variability}

\author{Namu Kroupa}
\affiliation{Astrophysics Group, Cavendish Laboratory, J.J. Thomson Avenue, Cambridge, CB3 0HE, UK}
\affiliation{Kavli Institute for Cosmology, Madingley Road, Cambridge, CB3 0HA, UK}
\affiliation{Yusuf Hamied Department of Chemistry, University of Cambridge, Lensfield Road, Cambridge, CB2 1EW, UK}
\email[show]{nk544@cam.ac.uk}
\correspondingauthor{Namu Kroupa}

\begin{abstract}
In quasar time-delay cosmography, the mass-sheet transformation with parameter $\lmst$ scales image magnifications by $\lmst^{-2}$ while leaving a quasar's variability rate $\eta$ invariant. Here, we introduce a method that combines this scaling with the quasar variability--luminosity relation to constrain $\lmst$ at the population level using \Gaia\ DR3 and DR4 light curves. Across the TDCOSMO and STRIDES lens samples, the resulting values agree in the mean with stellar kinematics within $2.0\sigma$. We conclude that reaching a 2\% constraint on $\lmst$ with future large samples is not limited by statistics, but by a systematic offset in lensed-image \Gaia\ $\eta$ relative to ground-based monitoring and additional lens-to-lens scatter.
\end{abstract}


\section{Introduction}
\label{sec:intro}

\begin{figure*}
\includegraphics[width=\textwidth]{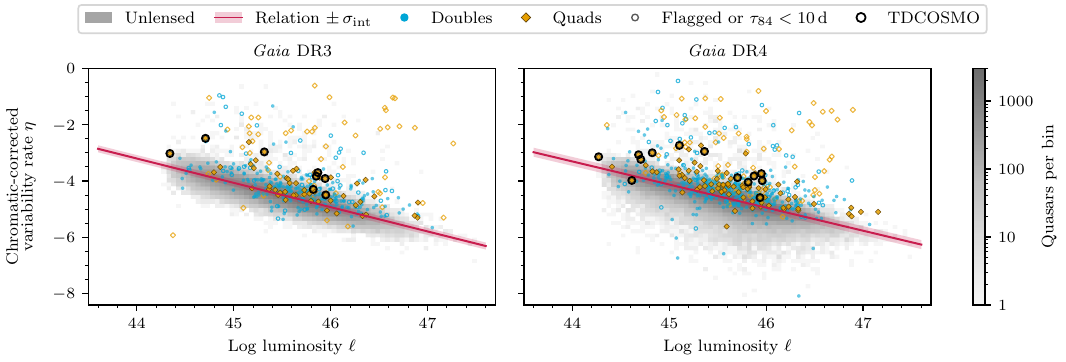}
\caption{Variability--luminosity relation constrained by unlensed quasars, from which lensed quasar images are systematically displaced toward higher apparent luminosity by gravitational magnification, enabling a direct constraint on $|\mu|$ and thus on $\lmst$. The panels show the chromatic-corrected variability rate $\eta+\alpha_D\log_{10}(\lrf/3000\,\text{\AA})$, using each release's fitted $\alpha_D$, against log luminosity $\ell=\log_{10}[\lambda L_\lambda(3000\,\text{\AA})/\mathrm{erg\,s^{-1}}]$ for variability-selected \Gaia\ DR3 (left) and unpreselected \Gaia\ DR4 (right) calibration quasars in gray, overlaid with the mixture-fit relation and narrow intrinsic scatter $\pm\sigma_\mathrm{int}$ in red (Equation~(\ref{eq:relation})). Lensed images of doubles (blue circles) and quads (orange diamonds) sit at their magnified luminosities, plotted as filled symbols if included in the variability fit, open symbols if flagged as blended or having $\tauE<10$\,d, and ringed in black for the four benchmark TDCOSMO lenses.}
\label{fig:eta_ell}
\end{figure*}

Time delays of lensed quasars measure $H_0$ \citep{Refsdal1964,Treu2022,Birrer2024} only up to the mass-sheet transformation \citep[MST;][]{Falco1985,Gorenstein1988,Saha2000,Schneider2013}, which leaves image positions and flux ratios unchanged but scales the delays, and hence $H_0$, by $\lmst=\lint(1-\kext)$ (with $\lint$ the internal mass-sheet parameter and $\kext$ the external convergence) and every magnification $|\mu|$ by $\lmst^{-2}$. This mass-sheet degeneracy is a leading systematic of time-delay cosmography \citep{Kochanek2020,Blum2020,BirrerTreu2021}. TDCOSMO constrains $\lint$ with deflector kinematics \citep{Birrer2020,Shajib2023,TDCOSMO2025,TDCOSMO2026}, which requires deep spectroscopy of every deflector and assumptions about its stellar orbits \citep{BirrerTreu2021}. Weak lensing around the deflector offers another route \citep{Khadka2024}, and absolute magnifications of standardizable sources break the MST directly \citep{Kolatt1998,Oguri2003,FoxleyMarrable2018,Birrer2022,Weisenbach2024,Li2026}, as measured for the lensed Type~Ia supernova iPTF16geu \citep{Goobar2017,More2017}, but such sources are rare. Lensed quasars are far more numerous, and the anticorrelation of quasar variability with luminosity \citep{VandenBerk2004,Bauer2009,Kozlowski2016,Caplar2017,Suberlak2021,Burke2021} makes short-timescale variability a luminosity indicator \citep{Sun2018,LagunaMiralles2026}; an earlier flux-space indicator \citep{Solomon2022} proved to be driven by self-correlation \citep{Burke2023}, which the magnitude-space, magnification-invariant rate used here does not share. \citet{Bauer2011,Bauer2012} used the shift of lensed quasars off the variability--luminosity relation to measure the weak-lensing magnification of quasars behind galaxy clusters. Here, we extend variability-based magnification measurements to strongly lensed quasars, introducing a method that breaks the MST at the population level with \Gaia\ \citep{Prusti2016} and without additional deflector spectroscopy.

Quasar optical variability is commonly modeled as a damped random walk \citep[DRW;][]{Kelly2009,MacLeod2010}, in which the rest-frame magnitude has covariance $\sigma^2e^{-|\Delta t|/\tau}$ and short-lag rate $D=\sigma^2/\tau$ (where the $\hat\sigma^2$ of \citealt{Kelly2009} equals $2D$), with variability amplitude decreasing with luminosity. Because quasars depart from a DRW at short lags and over decades \citep{Zu2013,Kasliwal2015,Stone2022,Yu2025} and DRW parameters are hard to recover from sparse light curves \citep{Kozlowski2017,Brewer2026}, we use $D$ as an empirical luminosity indicator rather than an exact physical description. A constant magnification leaves unchanged the observed-band variability rate $\eta\equiv\log_{10}[D/(\mathrm{mag^2\,d^{-1}})]$ measured in rest-frame days, so a calibrated $\eta$--luminosity relation predicts the unlensed brightness of a lensed source. \citet{LagunaMiralles2026} introduced a two-stage hierarchical calibration for unlensed quasars on \Gaia\ DR3, which published light curves only for variable sources \citep{Eyer2023,Vallenari2023}. By contrast, \Gaia\ DR4 publishes light curves for all sources \citep{GaiaDR4}, enabling us to calibrate the unpreselected population here and extend the method to lensed quasars.

This paper is structured as follows. Section~\ref{sec:method} presents our method and data, Section~\ref{sec:test} reports the mass-sheet constraints, Section~\ref{sec:systematics} examines systematic errors and survey forecasts, and Section~\ref{sec:conclusions} concludes.

\section{Method and Data}
\label{sec:method}

We first outline the conceptual basis of our method. Gravitational lensing shifts a quasar's apparent log luminosity $\ell$ horizontally by $\log_{10}|\mu|$ while leaving its intrinsic variability rate $\eta$ invariant, displacing lensed images off the unlensed $\eta$--$\ell$ relation (Figure~\ref{fig:eta_ell}; cf.\ \citealt{Bauer2011}). Inverting the calibrated relation at a lensed source's measured $\eta$ therefore predicts its unlensed brightness, and comparing this with the observed flux measures the absolute magnification $|\mu|$. Because a mass-sheet transformation scales every magnification as $|\mu|\propto\lmst^{-2}$, comparing the variability-inferred unlensed magnitude against a lens model's prediction directly constrains $\lmst$.

We now describe the method in detail. Following \citet{LagunaMiralles2026}, Stage~1 fits each light curve with a DRW plus white noise (log-uniform priors on $D$, $\tau$ and the noise amplitude) for posterior draws of the window-mean magnitude $\mwin$, $\eta$, and $\tau$, and Stage~2 fits
\begin{equation}
\mu_\eta=\etaD+d_D(\ell-45.5)-\alpha_D\log_{10}(\lrf/3000\,\text{\AA}),
\label{eq:relation}
\end{equation}
where $\ell=\log_{10}[\lambda L_\lambda(3000\,\text{\AA})/\mathrm{erg\,s^{-1}}]$ follows from $\mwin$ and $z$ \citep{Temple2021,Planck2020} and $\lrf$ is the rest-frame effective wavelength of the \Gaia\ $G$ band, by importance-reweighting Stage-1 draws. Because extreme outliers inflate a single-Gaussian scatter to $0.174(1)$ and $0.214(1)$\,dex, we replace it with a two-component Gaussian mixture consisting of a narrow component of intrinsic scatter $\sigma_\mathrm{int}$ and a broad outlier component \citep{Hogg2010}. Moving from DR3 to unpreselected DR4 flattens the slope $d_D$ from $-0.864(3)$ to $-0.821(2)$, weakens the chromatic term $\alpha_D$ from $2.57(1)$ to $2.11(1)$, widens $\sigma_\mathrm{int}$ from $0.125(1)$ to $0.160(1)$\,dex, and raises the outlier fraction from $0.54(4)\%$ to $4.3(1)\%$, increasing the single-quasar brightness floor from $0.361(3)$ to $0.486(3)$\,mag.

Extending this calibration to lensed quasars, all images $j$ of a lens come from the same source and therefore share one intrinsic variability rate $\eta$, apart from differential microlensing, which can also alter the observed variability \citep{Blackburne2010,Sluse2014,Tie2018,Vernardos2024}, and blending. We infer the unlensed source magnitude $m_s$ at the source redshift $z_s$ under a uniform prior via
\begin{equation}
p(m_s)\propto\int\mathrm{d}\eta\;\mathcal{N}\big(\eta\,\big|\,\mu_\eta(m_s,z_s),\sigma_\mathrm{int}^2\big)\prod_j \hat{L}_j(\eta),
\label{eq:msvar}
\end{equation}
where $\hat{L}_j(\eta)$ is a kernel-density estimate of the Stage-1 $\eta$ draws of image $j$ (proportional to its likelihood under the uniform Stage-1 prior on $\eta$), broadened in quadrature by an empirical per-image $\eta$ scatter from 155 DR4 lensed systems (0.04\,dex for quads and 0.195\,dex for doubles in DR4, compared with 0 and 0.11\,dex in DR3) for residual image-to-image differences. Multiplying $\hat{L}_j(\eta)$ across images combines all measurements of the same quasar, while the calibrated distribution $\mathcal{N}(\eta\,|\,\mu_\eta(m_s,z_s),\sigma_\mathrm{int}^2)$ is applied once per lens so that a single intrinsic-scatter draw is shared by all images. We include only images not flagged as blended and whose posterior 84th-percentile rest-frame damping timescale satisfies $\tauE\ge10$\,d. Transit-to-transit blending noise, a scan-angle-dependent signal of close pairs \citep{Holl2023}, is absorbed by the DRW as spurious short-timescale variability that inflates $\eta$, occurring in 7.9\% of DR4 lensed images compared with 0.05\% of unlensed quasars. Requiring $\tauE\ge10$\,d removes these contaminated light curves without selecting on magnification, since magnification leaves $\tau$ unchanged. Averaging the posterior $p(m_s)$ of Equation~(\ref{eq:msvar}) over Stage-2 posterior draws of $(\etaD,d_D,\alpha_D,\sigma_\mathrm{int})$ propagates the calibration uncertainty, and its mean and standard deviation give $\msvar\pm\sigma_\mathrm{var}$. For a linear relation, the uniform prior keeps $\msvar$ unbiased at fixed source brightness, so no luminosity-function prior is needed unless lens selection depends on variability or magnification \citep{Collett2016,Li2025}.

\begin{figure*}
\includegraphics[width=\textwidth]{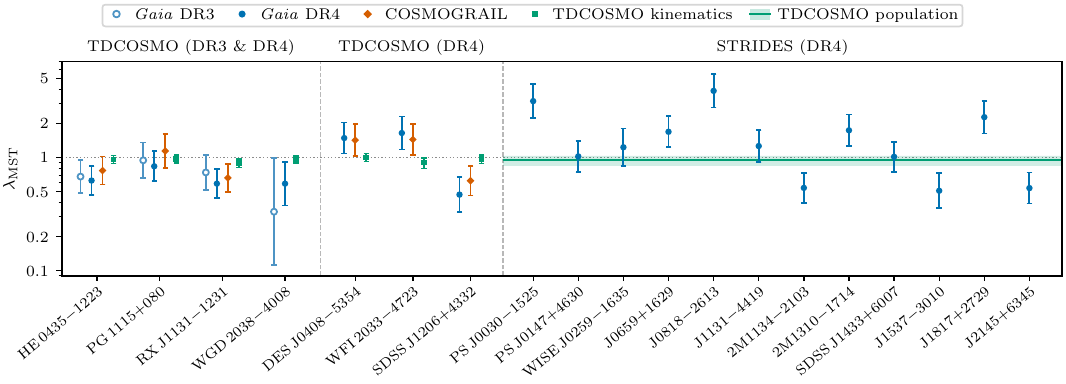}
\caption{Agreement between the mass-sheet parameter $\lmst$ inferred from \Gaia\ quasar variability and from TDCOSMO stellar kinematics across all lens samples, shown relative to each lens's published mass model with 68\% intervals and a dotted line at unity. The left section compares the four benchmark TDCOSMO lenses using \Gaia\ DR3 (open blue circles), \Gaia\ DR4 (filled blue circles), cross-calibrated DR4 COSMOGRAIL variability (orange diamonds), and TDCOSMO kinematics $\ltd$ (green squares). The middle section shows three additional TDCOSMO lenses measured with \Gaia\ DR4 and COSMOGRAIL alongside their kinematic $\ltd$ constraints, and the right section compares 12 STRIDES lenses on \Gaia\ DR4 against the TDCOSMO $\ltd$ population distribution, shown by the green median line and shaded 16th--84th percentile band.}
\label{fig:lambda}
\end{figure*}

By comparison, a lens model with magnifications $|\mu_j|$ predicts the unlensed source magnitude from the ratio of total image flux to total magnification, and comparing it with $\msvar$ yields the mass-sheet parameter via
\begin{align}
\msmod &= -2.5\log_{10}\!\left(\frac{\sum_j 10^{-0.4G_j}}{\sum_j |\mu_j|}\right), \label{eq:msmod} \\
\lvar  &= 10^{-(\msvar-\msmod)/5}. \label{eq:lvar}
\end{align}
Unlike Equation~(\ref{eq:msvar}), Equation~(\ref{eq:msmod}) combines all modeled images (using their mean \Gaia\ magnitudes $G_j$, \mbox{including} images excluded from the variability fit) rather than treating each image separately, since all images share one $\lmst$ and one $\msvar$. Summing in linear flux conserves flux across close pairs, averages down single-image microlensing and flux-ratio anomalies, and remains unbiased under microlensing unlike averaging single-image magnitudes. The per-lens uncertainty on $\msvar-\msmod$ adds in quadrature $\sigma_\mathrm{var}$, 0.2\,mag for flux-sum microlensing \citep[cf.][]{Vernardos2024}, 0.1--0.3\,mag for lens-model magnifications, and 0.28\,mag (0.53\,mag in DR3) for the shared DRW realization across images (calibrated from the \Gaia--COSMOGRAIL scatter).

We compare $\lvar$ against $\ltd=\lint(1-\kext)$ using $\lint$ from the TDCOSMO 2025 $\Lambda$CDM+Pantheon+ chain \citep{Brout2022} and each lens's $\kext$, or an equal-weight mixture of the eight TDCOSMO $\kext$ distributions for the STRIDES lenses. Across a sample, we take the inverse-covariance-weighted mean $\bar d$ of $d_L=\msvar-\msmod+5\log_{10}\ltd$ (including the shared 0.13\,mag $\lint$ covariance) to obtain the combined ratio $\lvar/\ltd=10^{-\bar d/5}$, quantifying agreement by $|\bar d|$ divided by its standard error. When lenses scatter beyond their individual uncertainties, we add an extra per-lens scatter fitted to the residuals $d_L-\bar d$.

\textit{Data.} We fit the \Gaia\ $G$-band light curves from DR3 \texttt{vari\_agn} \citep{Carnerero2023} and DR4 for SDSS DR14Q quasars \citep{Paris2018} in \Gaia--CRF3 \citep{GaiaCRF3}, excluding sources within 5\,arcsec of known lenses. The selection cuts of \citet{LagunaMiralles2026} ($0.5\le z\le3.5$, $\ge10$ epochs, $\mwin\le20$) keep 97,289 DR3 and 149,549 DR4 quasars, with 93,809 in common because most DR3-only quasars have $\mwin>20$ in DR4. The GraL catalog \citep{KroneMartins2018,Delchambre2019,Ducourant2026} gives 380 (DR3) and 579 (DR4) lensed images, 27\% and 25\% flagged as blended (\texttt{ipd\_frac\_multi\_peak}$\,>2$ or $\mathrm{RUWE}\ge1.4$) because close image pairs are hard to deblend \citep{Lemon2023}; DR4 light curves of these images also yield time delays \citep{Raiteri2026}.

We test seven TDCOSMO 2025 lenses, four with imaging magnifications (\lens{HE}{0435$-$1223} and \lens{PG}{1115+080}, \citealt{Chen2019}; \lens{RX}{J1131$-$1231}, \citealt{Suyu2013}; \lens{WGD}{2038$-$4008}, \citealt{Shajib2022}) and three less direct (\lens{DES}{J0408$-$5354}, \citealt{Shajib2020}; \lens{WFI}{2033$-$4723}, \citealt{Rusu2020} via \citealt{Bonvin2019}; \lens{SDSS}{J1206+4332}, \citealt{Birrer2019}), and 12 STRIDES lenses \citep{Treu2018} with automated single-plane power-law models \citep{Schmidt2023}, excluding J1721+8842 because it has two deflectors at different redshifts \citep{Dux2025}. To test \Gaia's lensed-image variability against spatially resolved ground-based photometry, we use two control datasets fitted with the same Stage-1 DRW model. First, deconvolved COSMOGRAIL light curves \citep{Donnan2021} cover six of the seven TDCOSMO lenses (all except \lens{WGD}{2038$-$4008}), providing an independent $\eta$, and hence $\lvar$ via Equations~(\ref{eq:relation}), (\ref{eq:msmod}), and (\ref{eq:lvar}), once shifted onto the \Gaia\ scale using 26 overlapping lenses to account for filter and cadence differences. Second, 4,995 unlensed Stripe~82 quasars \citep{MacLeod2012} measure the expected \Gaia--ground offset in the absence of lensing, isolating any bias specific to lensed \Gaia\ images.

\textit{Comparing DR3 and DR4.} Our single-Gaussian DR3 fit matches \citet{LagunaMiralles2026} within 0.03 in all parameters. For the 93,809 shared quasars, DR4 doubles the median rest-frame baseline (385 to 782\,d) and epochs (43 to 78), reducing $\eta$ errors by 30\%. Meanwhile, dropping DR3's variability preselection introduces a strongly one-sided, color-dependent low-$\eta$ tail absent in DR3. In DR4, the fraction of quasars whose low $\eta$ implies a source $>2$\,mag brighter than observed rises from 0.6\% in blue quasars ($\bprp<0.4$) to 37\% in red quasars ($\bprp>1.3$).

\section{Mass-Sheet Constraints}
\label{sec:test}

Across all samples, variability-inferred $\lmst$ agrees with kinematics within at most $2.0\sigma$ (Figure~\ref{fig:lambda}). On the four benchmark lenses, \Gaia\ DR4 gives \mbox{$\lvar/\ltd=0.70^{+0.14}_{-0.11}$}, a marginal $2.0\sigma$ downward offset that we examine as a systematic in Section~\ref{sec:systematics}, while \Gaia\ DR3 gives $0.80^{+0.19}_{-0.15}$, within $1.1\sigma$ of unity.

Ground-based COSMOGRAIL and Stripe~82 light curves improve the agreement and point to a bias in \Gaia\ $\eta$. Cross-calibrating COSMOGRAIL $\eta$ to \Gaia\ via 26 overlapping lenses yields an offset of $+0.31\pm0.04$\,dex and gives $\lvar/\ltd=0.86^{+0.19}_{-0.15}$, within $0.8\sigma$ of unity, for the three monitored benchmark lenses, while DR3 gives $0.99^{+0.24}_{-0.19}$, within $0.1\sigma$. By contrast, unlensed Stripe~82 quasars, corrected to the \Gaia\ $G$ band and sampling (which absorbs any sampling dependence of $D$ from non-DRW variability), yield an offset of only $+0.14\pm0.07$\,dex, revealing a lensed-image \Gaia\ excess $\Delta\eta=+0.17\pm0.08$\,dex. Removing $\Delta\eta$ shifts DR4 to $\lvar/\ltd=0.89^{+0.21}_{-0.17}$, within $0.6\sigma$ of unity, while cross-calibrating COSMOGRAIL with the unlensed offset gives $1.08^{+0.26}_{-0.21}$.

Larger samples show no apparent bias relative to kinematics, though they exhibit additional lens-to-lens scatter (Figure~\ref{fig:lambda}). Adding \lens{DES}{J0408$-$5354}, \lens{WFI}{2033$-$4723}, and \lens{SDSS}{J1206+4332} brings all seven TDCOSMO lenses to $\lvar/\ltd=0.85^{+0.18}_{-0.15}$, within $0.8\sigma$ of unity, with $0.74$\,mag of extra scatter, while COSMOGRAIL light curves for six of these lenses give $0.99^{+0.23}_{-0.18}$, within $0.1\sigma$. Similarly, the 12 STRIDES lenses give $\lvar/\ltd=1.35^{+0.30}_{-0.25}$, within $1.5\sigma$ of unity, with $1.25$\,mag of extra scatter.

\section{Systematic Errors}
\label{sec:systematics}

If interpreted as a physical mass-sheet effect, $\lvar/\ltd=0.70$ would lower the TDCOSMO $H_0$ to $\sim$50\,km\,s$^{-1}$\,Mpc$^{-1}$. More plausibly, it reflects a systematic in lensed-image \Gaia\ $\eta$. The prime candidate is $\Delta\eta=+0.17\pm0.08$\,dex (Section~\ref{sec:test}), consistent with scan-angle blending noise in \Gaia's 1D window photometry ($G>13$; \citealt{Riello2021,Holl2023}) that 2D ground-based deconvolution avoids. Through the inverted DR4 relation, this bias shifts $\msvar$ by $+0.52$\,mag and biases $\lvar$ low by a factor of $10^{-0.52/5}=0.79$, large enough to account for the downward offset. Because $\Delta\eta$ is uncertain to $\pm0.08$\,dex, or $\sim$0.25\,mag, and its origin is not yet modeled per lens, it cannot simply be subtracted out. Treating half the shift as a symmetric systematic uncertainty brings the four-lens offset to $1.7\sigma$, but leaves the method systematics-limited roughly an order of magnitude above the 0.04\,mag common-systematic level, corresponding to $\sim$2\% in $\lmst$, needed for precision cosmography. By contrast, statistical errors are not the limiting factor. With a baseline DR4 error of 0.84\,mag per double-image lens and systematics at that level, $\lmst$ reaches 2.9\% on $\sim$300 \Gaia\ DR4 GraL lenses \citep{Ducourant2026,Galluccio2026} and 2.2\% on $\sim$1,000 \textit{Euclid}/Rubin lenses \citep{OguriMarshall2010,Taak2023}, or 4.4\% and 2.9\% if the STRIDES scatter persists as random noise. Two further effects enter this budget. Unmodeled deflector extinction $A_G$ dims the images but not the source inferred from $\eta$, raising $\lvar$ by $10^{A_G/5}$ \citep{Falco1999,Eliasdottir2006}, so 0.04\,mag of extinction alone would exhaust the 2\% budget. Additive lens or host light $F_c$ in an image of quasar flux $F$ does not preserve magnitude-space variability, lowering $D$ by $[F/(F+F_c)]^2$ while brightening $G_j$ \citep[cf.][]{Tewes2013a}, so its net effect on $\lvar$ must be modeled per image. Reaching a reliable 2\% constraint therefore hinges not on sample size, but on controlling systematics to 0.04\,mag and explaining the extra scatter so it cannot hide a bias.

\section{Conclusions}
\label{sec:conclusions}

\Gaia\ DR4 light curves of unpreselected SDSS quasars reduce $\eta$ errors by 30\% over DR3 while flattening the $\eta$--luminosity relation, widening its intrinsic scatter, and revealing a one-sided, color-dependent low-$\eta$ tail. Across all lens samples, variability-inferred $\lmst$ agrees with TDCOSMO kinematics in the mean within at most $2.0\sigma$.

Reaching 2\% $\lmst$ will require characterizing the remaining systematics, including deflector dust \citep{Falco1999,Eliasdottir2006}, lens selection \citep{Collett2016,Li2025}, intrinsic color versus lens and host light, extrapolation past $\mwin=20$, and the extra lens-to-lens scatter, using \textit{Euclid} and Rubin per-image colors and lens light alongside image-to-image $\eta$ consistency checks. Instead of fitting each image independently with a pure DRW, a next step is to jointly model all images of a lens, as time-delay methods already do \citep{Tewes2013a,Hojjati2013,Tak2017,Meyer2023,Raiteri2026}, with \Gaia\ DR5 (10.5\,yr) and Rubin/LSST (10\,yr, six bands, PSF-deblended; \citealt{Yu2026}). Sharing one intrinsic light curve shifted by the time delays, together with per-image smooth microlensing trends and explicit scan-angle blending models \citep{Holl2023}, will directly separate intrinsic quasar $\eta$ from blending noise ($\Delta\eta$) and differential microlensing lens by lens.

\section*{Data Availability}

The \Gaia\ DR3 tables used are the epoch photometry (\dataset[doi:10.17876/gaia/dr.3/55]{\doi{10.17876/gaia/dr.3/55}}), \texttt{vari\_agn} (\dataset[doi:10.17876/gaia/dr.3/76]{\doi{10.17876/gaia/dr.3/76}}) and the \Gaia--CRF3 cross-match (\dataset[doi:10.17876/gaia/dr.3/94]{\doi{10.17876/gaia/dr.3/94}}). The DR4 data \citep{GaiaDR4} are public in the ESA \Gaia\ Archive (\dataset[doi:10.57780/esa-da4c46f]{\doi{10.57780/esa-da4c46f}}). The SDSS DR14Q \citep{Paris2018} and GraL \citep{Ducourant2026} catalogs are in VizieR (\dataset[VII/286]{https://cdsarc.cds.unistra.fr/viz-bin/cat/VII/286} and \dataset[doi:10.26093/cds/vizier/bc-p3/ldef]{\doi{10.26093/cds/vizier/bc-p3/ldef}}). The COSMOGRAIL light curves are from the compilation of \citet{Donnan2021} (\dataset[doi:10.5281/zenodo.5060008]{\doi{10.5281/zenodo.5060008}}), which collects the COSMOGRAIL releases \citep[among them][]{Eulaers2013,Courbin2018,Bonvin2018,Bonvin2019,Millon2020}, except for \lens{RX}{J1131$-$1231} \citep{Tewes2013b}, taken from CDS catalog J/A+A/556/A22 (\dataset[doi:10.26093/cds/vizier.35560022]{\doi{10.26093/cds/vizier.35560022}}). The Stripe~82 quasar light curves \citep{MacLeod2012} are at \dataset[Stripe 82 quasar light curves]{https://faculty.washington.edu/ivezic/macleod/qso_dr7/}, and the TDCOSMO 2025 likelihoods and chains at \dataset[TDCOSMO 2025 public release]{https://github.com/TDCOSMO/TDCOSMO2025_public/tree/d7f38db341f68be1df0d9ac1fc528c45113f94cf}. The derived data products and analysis code are available from the corresponding author on reasonable request.

\begin{acknowledgments}
N.\,K.\ thanks Will Handley for helpful discussions and was supported by the Harding Distinguished Postgraduate Scholarship. This work used the DiRAC Extreme Scaling service (Tursa) at the University of Edinburgh, managed by the EPCC on behalf of the STFC DiRAC HPC Facility (\url{www.dirac.ac.uk}). The DiRAC service at Edinburgh was funded by BEIS, UKRI and STFC capital funding and STFC operations grants. DiRAC is part of the UKRI Digital Research Infrastructure.

This work has made use of data from the European Space Agency (ESA) mission
{\it Gaia} (\url{https://www.cosmos.esa.int/gaia}), processed by the {\it Gaia}
Data Processing and Analysis Consortium (DPAC,
\url{https://www.cosmos.esa.int/web/gaia/dpac/consortium}). Funding for the DPAC
has been provided by national institutions, in particular the institutions
participating in the {\it Gaia} Multilateral Agreement.

Funding for the Sloan Digital Sky Survey IV has been provided by the Alfred P. Sloan Foundation, the U.S. Department of Energy Office of Science, and the Participating Institutions. SDSS acknowledges support and resources from the Center for High-Performance Computing at the University of Utah. The SDSS web site is www.sdss4.org.

SDSS is managed by the Astrophysical Research Consortium for the Participating Institutions of the SDSS Collaboration including the Brazilian Participation Group, the Carnegie Institution for Science, Carnegie Mellon University, Center for Astrophysics \textbar{} Harvard \& Smithsonian (CfA), the Chilean Participation Group, the French Participation Group, Instituto de Astrof{\'\i}sica de Canarias, The Johns Hopkins University, Kavli Institute for the Physics and Mathematics of the Universe (IPMU) / University of Tokyo, the Korean Participation Group, Lawrence Berkeley National Laboratory, Leibniz Institut f{\"u}r Astrophysik Potsdam (AIP), Max-Planck-Institut f{\"u}r Astronomie (MPIA Heidelberg), Max-Planck-Institut f{\"u}r Astrophysik (MPA Garching), Max-Planck-Institut f{\"u}r Extraterrestrische Physik (MPE), National Astronomical Observatories of China, New Mexico State University, New York University, University of Notre Dame, Observat{\'o}rio Nacional / MCTI, The Ohio State University, Pennsylvania State University, Shanghai Astronomical Observatory, United Kingdom Participation Group, Universidad Nacional Aut{\'o}noma de M{\'e}xico, University of Arizona, University of Colorado Boulder, University of Oxford, University of Portsmouth, University of Utah, University of Virginia, University of Washington, University of Wisconsin, Vanderbilt University, and Yale University.
\end{acknowledgments}

\facilities{Gaia, Sloan, HST, Keck:II (NIRC2), Euler1.2m (C2, ECAM), Max Planck:2.2m (WFI), CTIO:1.3m (ANDICAM), Liverpool:2m, Mercator1.2m (MEROPE), HCT, Maidanak:1.5m}

\software{Astropy \citep{Astropy2013,Astropy2018,Astropy2022}, h5py (\url{https://docs.h5py.org}), JAX \citep{Bradbury2018}, \textsc{lenstronomy} \citep{Birrer2018,Birrer2021}, Matplotlib \citep{Hunter2007}, NumPy \citep{Harris2020}, NumPyro \citep{Phan2019,Bingham2019}, pandas \citep{McKinney2010}, PyArrow (\url{https://arrow.apache.org}), SciPy \citep{Virtanen2020}}

\bibliographystyle{aasjournalv7}
\bibliography{refs}

\end{document}